\documentclass[twocolumn,amsmath,amssymb,showpacs,superscriptaddress,showkeys,floatfix,prb]{revtex4-1}
\usepackage{graphicx}
\usepackage{dcolumn}
\usepackage{multirow}
\usepackage{bm}
\usepackage[T1]{fontenc}      
\usepackage[utf8]{inputenc}  
\usepackage{rotating}
\usepackage{placeins}
\usepackage{color}

\begin{document}

\title{Anisotropic high and low-frequency Raman polar response in group IV Metal Monochalcogenide Germanium Selenide}

\author{J. Ribeiro-Soares}
\email{jenaina.soares@ufla.br}
\affiliation{NanoMat Group, Laboratory of Advanced Materials and Strategic Minerals (LMM) and Multiuser Nanospectroscopy Laboratory (LMN), Department of Physics, Institute of Natural Science, Federal University of Lavras, P.O. Box. 3037, 37200-900, Lavras, Minas Gerais, Brazil.}
\affiliation{Departamento de F\'{\i}sica, Universidade Federal de Minas Gerais, Belo Horizonte, MG, 30123-970, Brazil}

\author{D. S. Santos}
\affiliation{Departamento de F\'isica, Instituto de Ciências Naturais, Universidade Federal de Lavras, Lavras, MG, 37200-000, Brazil}

\author{L. M. Malard}
\affiliation{Departamento de F\'{\i}sica, Universidade Federal de Minas Gerais, Belo Horizonte, MG, 30123-970, Brazil}


\author{B. R. A. Neves}
\affiliation{Departamento de F\'{\i}sica, Universidade Federal de Minas Gerais, Belo Horizonte, MG, 30123-970, Brazil}

\author{D. J. Late}
\affiliation{Universal AI University, Karjat, Maharashtra, 410201, India.}

\author{A. Jorio}
\affiliation{Departamento de F\'{\i}sica, Universidade Federal de Minas Gerais, Belo Horizonte, MG, 30123-970, Brazil}

\author{R. Longuinhos}
\email{raphael.lobato@ufla.br}
\affiliation{NanoMat Group, Laboratory of Advanced Materials and Strategic Minerals (LMM) and Multiuser Nanospectroscopy Laboratory (LMN), Department of Physics, Institute of Natural Science, Federal University of Lavras, P.O. Box. 3037, 37200-900, Lavras, Minas Gerais, Brazil.}

\date{Submitted on \today}

\begin{abstract}

Germanium selenide (GeSe) is a low-symmetry layered semiconductor whose anisotropic optical and vibrational properties are governed by its puckered orthorhombic crystal structure. Here we investigate the anisotropic Raman response of bulk GeSe by using polarization-dependent Raman spectroscopy for both high- and low-frequency vibrational modes (< 100 cm$^{-1}$), theoretical modelling, and first-principles computational simulations. Our results show that the calculated wavenumbers for the non-degenerate $A_{g}$ and $B_{3g}$ Raman-active modes are in good agreement with the experimentally obtained data, allowing the assignment of all Raman-active modes accessible in the backscattering geometry. We demonstrate that the low-frequency interlayer shear modes exhibit polarization-dependent behavior and provide direct signatures of the anisotropic interlayer coupling in GeSe. Furthermore, the intensity angular dependences agree with the semiclassical modelling based on the Raman tensors with imaginary components for the $A_{g}$ modes, revealing the important role of absorption and anisotropy effects in the anisotropic optical response of this material under 633 nm excitation. The present results establish a comprehensive Raman fingerprint for bulk GeSe and provide a practical framework for future investigations of strain, structural perturbations, dimensionality-dependent phenomena, and interlayer interactions in orthorhombic layered semiconductors.



\end{abstract}


\maketitle

\section{\label{sec:level1}Introduction}


Since graphene was experimentally isolated in $2004$ by Novoselov and Geim,\cite{novoselov2004electric} many other layered two-dimensional ($2D$) materials are being rediscovered at the nanoscale, motivated by the thickness-dependent new electrical, physical, chemical, optical, mechanical, and thermal promising properties previously unnoticed in their bulk counterparts\cite{ferrari2015science}. In these cases, the symmetry lowering along the stacking axis is induced by the exfoliation process, giving origin to new layer-number-dependent phenomena. The in-plane layer symmetry is also of fundamental importance to the observed properties. The most frequently studied two-dimensional materials like graphene and transition metal dichalcogenides (TMDCs) occur with high lattice symmetries (in exception of $1$T structures like ReS$_{2}$ or WTe$_{2}$, or the $1$T$^{\prime}$ MoTe$_{2}$\cite{song2016plane,qiao2016polytypism,beams2016characterization}), presenting in-plane isotropic behaviour. From another side, some materials with low-symmetry and a puckered-orthorhombic lattice structure like black phosphorus (BP), tin selenide (SnSe), germanium sulfide (GeS), and germanium selenide (GeSe), were reported to present in-plane anisotropic optical, thermoelectric, and electrical properties\cite{ribeiro2015unusual,wang2017short,sist2017high,tan2017anisotropic,yang2018highly,kushnir2019ultrafast,kennes2020one}.

Recently, the group IV metal monochalcogenides (GIVMM) of the $MX$ form ($M$ = Ge, Sn; $X$ = S, Se) was added to the $2D$ layered materials family as semiconductors complementing the optical properties in a band gap range specially suitable to photovoltaic applications ($1.1$-$1.5$ eV). Considering all the isostructural materials from the GIVMM family, only bulk GeSe possess a direct band gap ($1.16$ eV)\cite{hu2015gese}. It is a \emph{p}-type semiconductor, and its monolayer band gap is expected to be tuned in a wide energy range through strain engineering and oxygen contamination \cite{vaughn2010single,de2016effects}. Due to its nanosheets morphologies, relatively high stability and environmental sustainability\cite{sutter2022free}(are made up with earth abundant elements and lower toxicity than other compounds used for photovoltaic applications, e.g., Pb, Cd), GeSe has attracted considerable interest due to its tunable electronic structure, environmental stability, and potential for optoelectronic and energy-related applications.\cite{vaughn2010single,antunez2011tin,xue2012anisotropic,wang2017short,kushnir2019ultrafast,kennes2020one,boukhvalov2021revisiting,sutter2022free}.

Beyond its electronic properties, GeSe and other GIVMM materials have become models for the understanding of anisotropic light-matter interactions in low-symmetry materials. Their strong direction-dependent optical response, in addition to their interlayer interactions enable the engineering of polarization-dependent optoelectronics and to use the coupling between crystal structure and vibrational properties\cite{zhou2018highly,xin2020polarization,tolloczko2021optical,suk2024ultrafast}. Photodetectors fabricated from micrometer-size GeSe single-crystals presented remarkable anisotropic on/off switching properties\cite{xue2012anisotropic,mukherjee2013nir,wang2017short,zhou2018highly,xin2020polarization,suk2024ultrafast}, showing the fundamental role of crystallographic orientation identification for applications development. 

Polarization-resolved Raman spectroscopy has become one of the most powerful tools for probing crystal orientation, anisotropic optical response, and interlayer coupling in low-symmetry layered materials. In GeSe, previous studies have focused primarily on the high-frequency Raman-active modes\cite{wang2017short}, revealing intensity patterns related to its puckered orthorhombic structure. The low-frequency interlayer phonons (< $100$ cm$^{-1}$) are particularly important to directly probe interlayer interactions, mechanical anisotropy, structural perturbations, and lattice dynamics, providing information that is inaccessible through the high-frequency optical phonons alone. However, a comprehensive understanding of the complete Raman spectra, including the low-frequency interlayer phonons for GeSe remains lacking.

Here we combine polarization-dependent Raman spectroscopy including the low-frequency modes, Density Functional Theory (DFT), and semiclassical Raman tensor analysis to investigate the complete anisotropic Raman response of bulk GeSe, including both high- and low-frequency vibrational modes. The experiments focused on a thin monocrystalline flake, obtained by mechanical exfoliation, and excited with the $633$ nm laser line. We demonstrate that the low-frequency interlayer phonons exhibit polarization-dependent behavior and that the $A_{g}$ response can only be accurately described by considering complex Raman tensor elements associated with absorption effects. The $B_{3g}$ modes maintain their same flower-like behaviour, irrespectively to absorption factors. These results establish a comprehensive Raman fingerprint of GeSe, providing practical framework for crystallographic orientation determination, to probe mechanical properties and structural modifications like strain, defects and interlayer coupling in anisotropic monochalcogenides, topics of fundamental importance for device fabrication and further developments.

\section{Methods}
\subsection{\label{sec:ComputationalMethod}Computational methods}

First-principle calculations were performed using density-functional theory (DFT),\cite{hohenberg1964inhomogeneous,kohn1965self-consistent} and density-functional perturbation theory (DFPT)\cite{baroni2001phonons} as implemented in the Plane-Wave Self-Consistent Field (Pwscf) and PHonon packages of the \textsc{Quantum-ESPRESSO} distribution.\cite{giannozzi2009quantum} The Brillouin zone integrations were performed within Monkhorst-Pack scheme\cite{monkhorst1976special} using $8\times8\times4$ $\Gamma$-centered grids for the bulk. For lattice and atomic positions optimizations, convergence was achieved for forces and stress lower than 0.1 mRy/bohr and 50 MPa respectively. In these calculations, the exchange-correlation energy is evaluated within local density approximation (LDA), using Perdew-Zunger's parametrization\cite{perdew1981self-interaction} (similar results were obtained using Perdew-Wang's parametrization). The electron-ion interaction were described using a modified Bachelet-Hamann-Schulter (BHS)\cite{bachelet1982pseudopotentials,gonze1991analysis} scheme for norm-conserving pseudopotentials. The plane wave kinetic energy cutoff to describe the electronic wave functions (charge density) was set to 60 Ry (240 Ry). The vibrational frequencies, non-resonant Stokes Raman and infrared spectra were computed using density functional perturbation theory (DFPT).\cite{baroni2001phonons,lazzeri2003first-principles,porezag1996infrared}

\subsection{\label{sec:ExperimentalMethod}Experimental methods}

The precursor bulk single-crystal sample of GeSe was acquired from $2D$ \emph{Semiconductors}. Samples with flakes of thickness of the order of several nanometers were prepared by using the scotch-tape mechanical exfoliation method, as described in Ref.\cite{novoselov2004electric}. For thickness determination, topographic images were made with an AFM Nanoscope $8$ (Bruker) using the PeakForce Tapping technique with a ScanAsystAir probe with a nominal radius of $2$ nm. The thin sample was deposited onto a glass cover slip, with the measurement being performed in the surface protected by this transparent substrate. The exfoliation procedure was performed with the tape, exfoliated material, and substrate maintained at $100^{\circ}$C during $100$ seconds on top of a hot plate, as described in Ref. \cite{huang2015reliable}. This step was performed to improve adhesion and to avoid water or gas presence between sample and substrate, improving the quality of this deposition.

For the Raman spectroscopy experiment, the $633$ nm ($1.96$ eV) laser line provided by a He-Ne laser was used. The light was focused by a $50\times$ and $0.60$ Numerical Aperture (NA) air objective lens. The polarization-dependent Raman scattering measurements were performed by using an \emph{Andor}$^{TM}$ spectrometer, with $50$ $\mu$m slit aperture and a $600$ grooves/mm grating, with a Charge Coupled Device detector. Low-frequency interlayer modes were also obtained, and the Rayleigh scattering was suppressed by the use of low-frequency Notch filters. Due to the sample's photosensitivity, the Raman measurement was performed in the surface encapsulated by the cover slip by using an excitation light power of $1$ mW with this encapsulation, controlled by neutral density filters. The backscattering experimental configuration scheme was used to obtain the Raman spectra with Stokes and Anti-Stokes components and low-frequency modes. The incident light in this setup was polarized along the vertical direction, with the so-called parallel- and cross-polarization configurations obtained by the addiction of a polarizer in the optical path. The typical acquisition was of $6$ accumulations of $10$ seconds. The sample was on top of a rotation stage, rotating nearly $10^{\circ}$ for subsequent acquisitions. The Raman intensity was obtained by the subtraction of a linear background and by fitting the spectra with Lorentzian functions. To perform this procedure, it was necessary to keep fixed the peak's frequency and full-width at half maximum.

\section{Results and Discussion}

\subsection{\label{PolarRaman}Unpolarized and polarized Raman spectroscopy}

\begin{figure}[h!]
\centering
\includegraphics[scale=0.7]{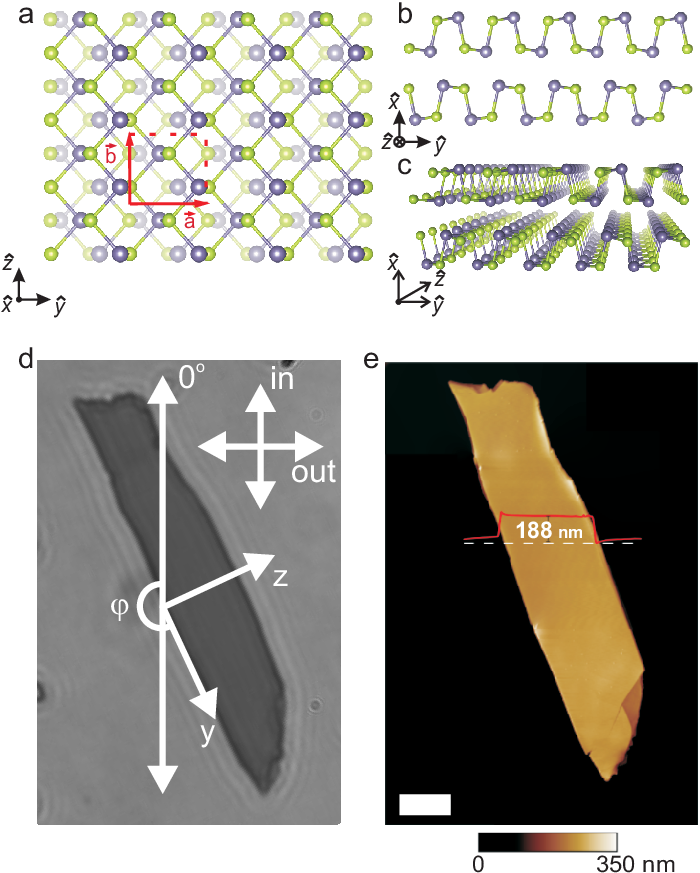}\\
\caption{\label{51} Crystal lattice structure of bulk GeSe, optical and atomic force microscopy images. Green and blue spheres are used to indicate semimetal (germanium) and chalcogen (selenium) atoms, respectively. (a) Top view of bulk GeSe crystal. (b) and (c): two layer stacking seen from side and perspective views, respectively. (d) Optical image of the flake, from the Raman-integrated inverted microscope point of view. The orientation of the incident laser polarization and the scattered signal polarization are indicated by the white arrows ``in'' and ``out'', respectively, representing here the cross-polarization measurement situation. The $\varphi$ is the angle between the incident laser polarization (coincident with the initial crystal position) and the $y$ direction in the actual crystal position. (e) Atomic force microscopy image of the GeSe flake with $\sim 190$ nm. The scale bar corresponds to $4$ $\mu$m.}
\end{figure}

The GeSe bulk crystal belongs to the $D^{16}_{2h}$ space group [in Schönflies notation, or \#62 in the International Tables for Crystallography \cite{ITCA2005}]. The two adjacent layers are displaced one from another and with an inverted orientation, weakly bonded by van der Waals interactions, as shown in the top view in figure \ref{51} (a), and clarified in the lateral and perspective views displayed in figures \ref{51} (b) and (c). The $z$- and $y$-axes correspond to the in-plane zigzag and armchair directions, while the $x$-axis corresponds to the stacking direction, in which the exfoliation is expected to commonly occurs. The primitive orthorhombic cell has 8 atoms, 4 in each layer, as shown in the red rectangle of figure \ref{51} (a). Its unity cell dimensions are: $a = 4.38$ \AA, $b = 3.82$ \AA \hspace{0.1 cm} and $c = 10.79$ \AA, with $c$ being the out-of-plane axis.\cite{chandrasekhar1976raman}

\begin{figure}[h!]
\centering
\includegraphics[scale=0.7]{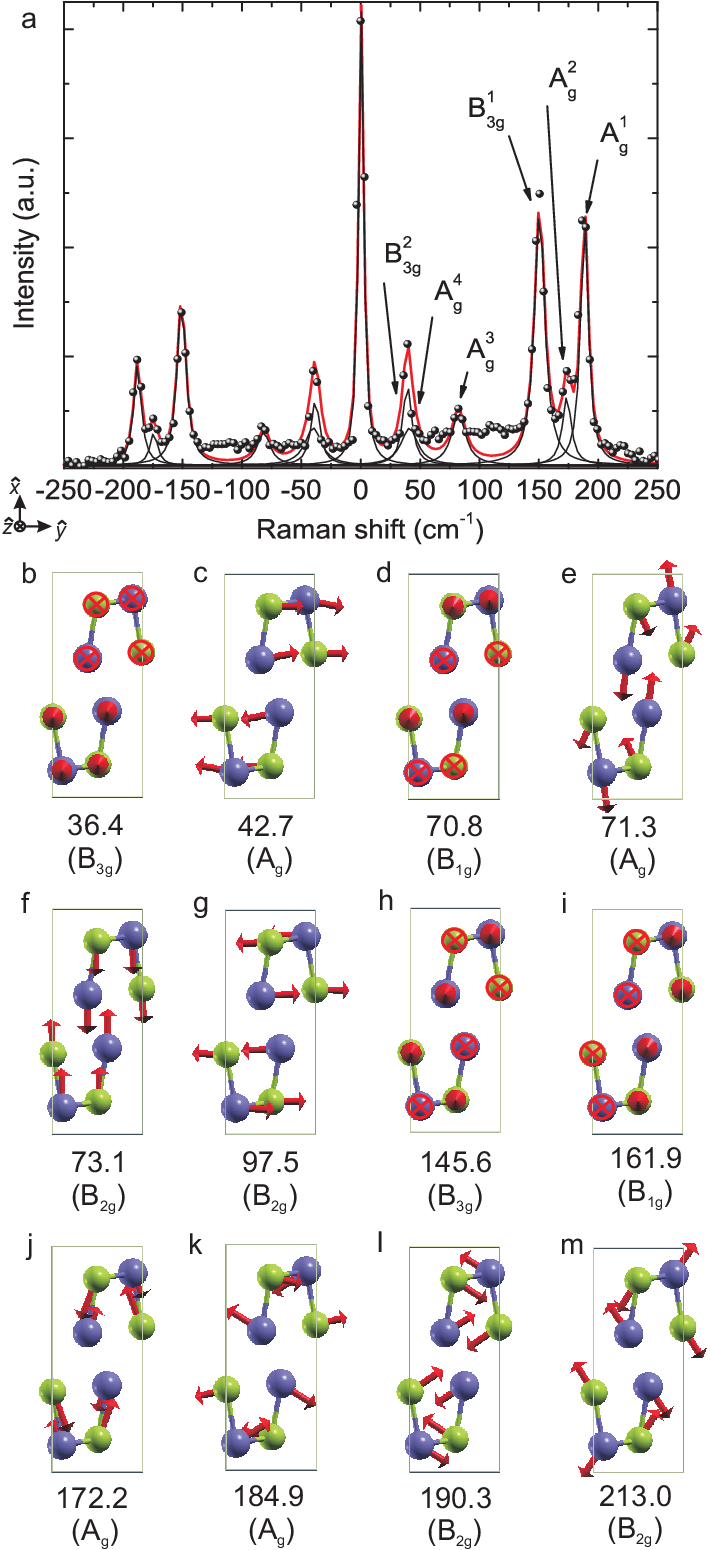}\\
\caption{\label{52} Room-temperature non-polarized Raman spectra of the GeSe flake (a), DFT-calculated Raman-active mode frequencies, their respective atomic displacements and irreducible representations (b) - (m). The irreducible representations for the modes allowed in this geometry are indicated by the arrows in (a).}
\end{figure}



The exfoliated samples exhibit commonly several flakes with straight edges, making it ease to choose well-defined references for polarization orientation. The non-polarized Raman spectrum acquisition was performed in backscattering geometry in the flake of $\sim 190$ nm in thickness and is shown in Figure \ref{52} (a). The six Raman-active modes acquired and allowed for this scattering geometry are of $A_{g}$ and $B_{3g}$ symmetries. The $A_{g}^{1}$, $A_{g}^{2}$, $A_{g}^{3}$, and $A_{g}^{4}$ modes were found at the frequencies of $\sim$ $188.0$, $173.6$, $82.4$, and $41.0$ cm$^{-1}$, respectively, while the $B_{3g}^{1}$ and $B_{3g}^{2}$ have the frequencies of $\sim$ $150.7$ and $39.0$ cm$^{-1}$, respectively. The assignment of the modes were based on symmetry analysis of the calculations results. The irreducible representation associated to each vibrational mode is indicated on the spectrum. As shown in Figure \ref{52} (b) and (c), the $B_{3g}^{2}$ and $A_{g}^{4}$ are low-frequency interlayer shear modes in which the layers are moving in the $z$ (zigzag) and $y$ (armchair) directions against each other, respectively, and are accessible in this scattering geometry. Contrary to other layered materials with a honeycomb structure, these shear modes are non-degenerate, which is a signature of the orthorhombic structure of this material, breaking the in-plane degeneracy of these modes. Figure \ref{52} (f) corresponds to the low-frequency interlayer breathing mode, in which one layer move against the other in the $x$ direction, not accessible in the backscattering geometry\cite{zhang2016review}.

The experimental frequencies shown here are in good agreement with the experimental works\cite{chandrasekhar1976raman,zhang2016review} for bulk GeSe, showing that the $\sim 190$ nm flake, at least from the structural point of view, is thick enough to be considered bulk, as meaningful frequency differences were not found with the reduction in the $x$ direction induced by the exfoliation procedure. The results also agree reasonably with the DFT-calculated results presented here, specially for the modes with lower frequency. The complete twenty four bulk GeSe vibrational modes (Raman, infrared, acoustic and silent) obtained from DFT calculations and experimental measurements in this work, as well as experimental measurements of other references, are summarized in Table SI in the Supplementary Material.







\begin{figure*}[ht!]
\centering
\includegraphics[scale=0.8]{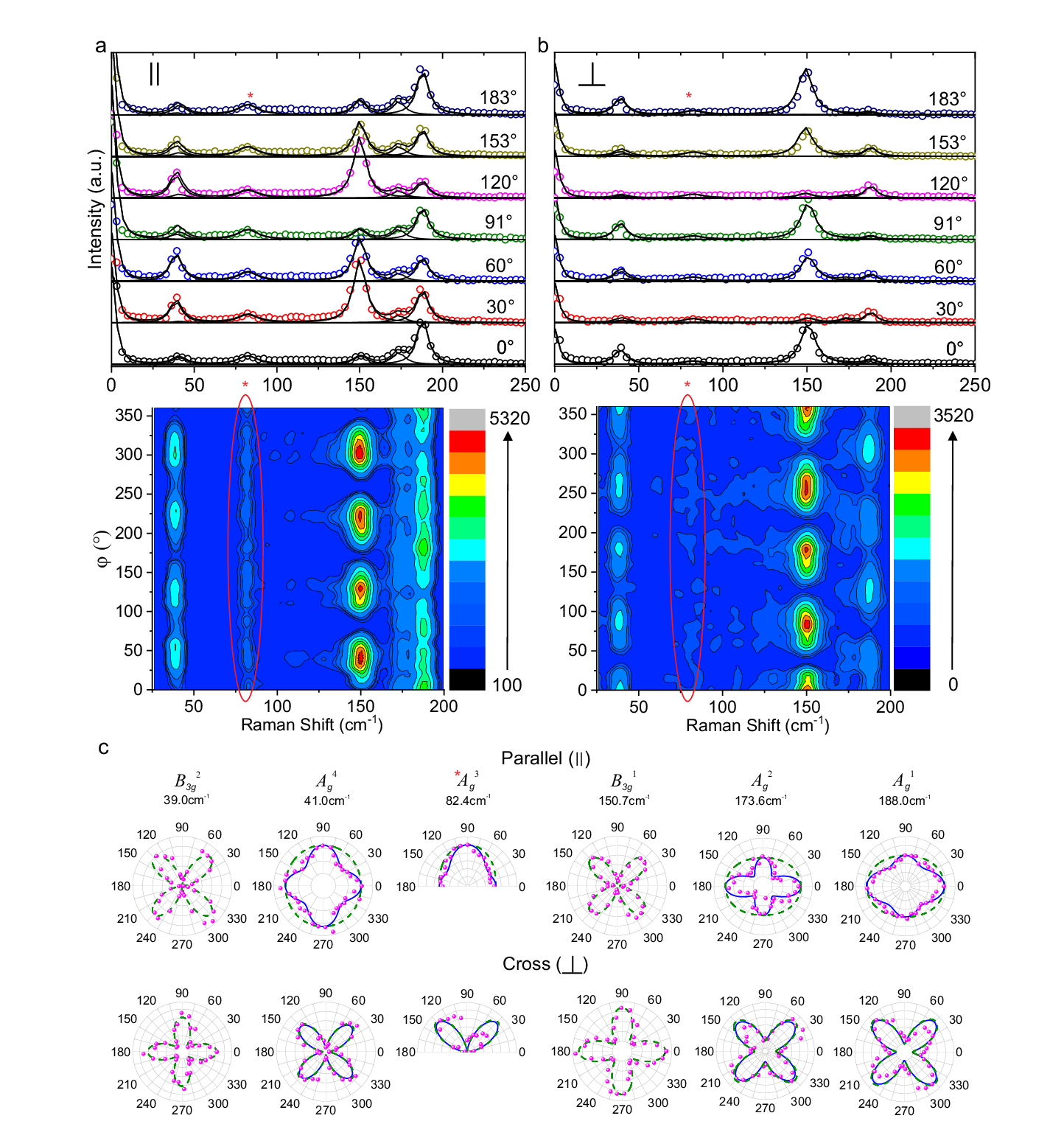}
\caption{\label{54} Polarized-Raman scattering spectra of layered GeSe at (a) parallel- ($\parallel$), and (b) cross- ($\perp$) polarizations at different sample rotation angles, and their respective contour color maps. In (c) the intensity vs. angle plots are given for the $A^{1}_{g}$, $A^{2}_{g}$, $A^{3}_{g}$, $A^{4}_{g}$ ($188.0$, $173.6$, $82.4$, and $41.0$ cm$^{-1}$, respectively), and $B^{1}_{3g}$ and $B^{2}_{3g}$ ($150.7$ and $39.0$ cm$^{-1}$, respectively) Raman-active modes, for parallel- and cross-polarization configurations. The pink spheres correspond to experimental data. The red continuous line is the conventional fitting of the experimental data, without the phase difference $\theta_{cb}$ inclusion. The blue continuous line is the fitting considering both the $|c/b|$ Raman tensor ratio and the phase difference $\theta_{cb}$, with the values given in Table \ref{tab54}. The red asterisk indicates that the $A^{3}_{g}$ data used is from a high-power ($4$ mW) measurement in a different sample location, as shown and explained in figures S$1$, S$2$, and S$3$ from the Supplementary Material, because it was not visible in the low-power experiment shown here.}
\end{figure*}


To elucidate the Raman intensity angular dependence of the different GeSe Raman-active modes and its anisotropic behaviour, a polarization-dependent Raman experiment was performed for the GeSe flake in backscattering geometry. The parallel and cross-polarization configurations were used, with the angle between the incident light direction and the major sample's edge defined as the $y$ crystal's direction ($\varphi$) being changed by rotating the sample [see Figure \ref{51} (d)]. Figures \ref{54} (a) and (b) present a stacking of Raman spectra with different angles $\varphi$ obtained in parallel- and cross-polarization configurations, respectively, as well as their contour color map. The polar plots for $A_{g}$ and $B_{3g}$ vibrational modes display clear difference. The $A^{1}_{g}$ and $A^{2}_{g}$ modes reach maximum intensity at $0^{\circ}$ and $180^{\circ}$, coincident with the defined $y$ direction, possessing a period of $180^{\circ}$. On the other hand, the $B_{3g}$ modes possess different symmetry, with a $90^{\circ}$ period for intensity maxima, and intensity minimum occurring along both $y$ and $z$ directions. 

In the low-frequency regime the $A_{g}^{3}$ and $A_{g}^{4}$ modes present maximum intensity at $90^{\circ}$ and $270^{\circ}$, along the defined $z$ direction. The $A_{g}^{3}$ mode seems to develop an unidentified behaviour in the cross-polarization setup, but if higher power levels are used, it also appears in this configuration, following a similar trend to that exhibited by the $A_{g}^{4}$ mode [see Figure S$1$ (b) in the Supplementary Material]. In the case of the example of higher laser power ($4$ mW) in figures S$1$ (a,b) and S$2$ (a,b), the detected peaks appears at lower frequencies, a phenomena that can be attributed to the heating induced by the high laser power. A similar trend was observed in temperature-dependent studies of SnS\cite{xia2016physical}, another orthorhombic material from the GeSe family. The experiments shown here in the main text were done with the $1$ mW laser power, without the observation of frequency changes, so heating effects can be reasonable excluded in a first approximation in this situation.

The semiclassical modelling of the polar dependence can be used to clarify the Raman-active mode intensity polar dependence observed for GeSe. In this case, the intensity of the scattering $S$ is given by:\cite{loudon2001raman,peter2010fundamentals}

\begin{equation}\label{IntensityGeral}
S\propto \left\vert \hat{e}_{i}\cdot \widetilde{R}\cdot
\hat{e}_{s}\right\vert ^{2}.
\end{equation}%

being $\hat{e}_{i}$ and $\hat{e}_{s}$ the incident and scattered light electric field polarization unitary vectors, respectively, and $\tilde{R}$ the Raman tensors for each Raman active vibrational mode. The vectors $\hat{e}_{i}$ and $\hat{e}_{s}$ are in the $yz$ plane, and they can be written as, for the parallel-polarization case, $\hat{e}_{i} =\hat{e}_{s}= (0, \cos \varphi , \sin \varphi)$ and, for the cross-polarization case, as $\hat{e}_{i} = (0, \cos \varphi, \sin \varphi)$ and $\hat{e}_{s} =(0, -\sin \varphi, \cos \varphi)$.
\begin{table}[!ht]
  \centering
  \caption{\label{tab52} Raman tensors with imaginary components for the $A^{1}_{g}$, $A^{2}_{g}$, $A^{3}_{g}$, $A^{4}_{g}$ ($188.0$, $173.6$, $82.4$, and $41.0$ cm$^{-1}$, respectively), and $B^{1}_{3g}$ and $B^{2}_{3g}$ ($150.7$ and $39.0$ cm$^{-1}$, respectively) Raman-active modes observed experimentally in the backscattering geometry.}
  \begin{ruledtabular}
    \begin{tabular}{ccc}
      Modes & $A_{g}^{1,2,3,4}$   & $B_{3g}^{1,2}$    \\
       \hline
       Raman  & \multirow{2}{*}{$\begin{pmatrix}
      |a|e^{i\theta_{a}} & 0 & 0 \\
      0 & |b|e^{i\theta_{b}} & 0 \\
      0 & 0 & |c|e^{i\theta_{c}} \\
    \end{pmatrix}$}  & \multirow{2}{*}{$\begin{pmatrix}
      0 & 0 & 0 \\
      0 & 0 & |g|e^{i\theta_{g}} \\
      0 & |g|e^{i\theta_{g}} & 0 \\
    \end{pmatrix}$}   \\
    Tensors &  &    \\
     &  &    \\
     \end{tabular}
  \end{ruledtabular}
\end{table}

A phonon mode shows measurable intensity in the Raman spectra when $|\hat{e}_{i} \cdot \widetilde{R} \cdot \hat{e}_{s}|^{2} \neq  0$. Therefore, using the incident and scattered unitary vectors and Raman tensors typically found in literature for $D_{2h}$ orthorhombic structures\cite{loudon1964raman} for the $A_{g}$ and $B_{3g}$ backscattering-accessible modes in parallel- ($\parallel$) and cross-polarization ($\perp$) configurations, it is possible to obtain equations to adjust the experimental data. While performing this procedure, we notice that, similarly to the case of black phosphorus,\cite{ribeiro2015unusual,kim2015anomalous} GeSe is an absorptive material, which means that when considering its Raman tensors it is necessary to take into account the imaginary part of its components, as included in Table \ref{tab52}. When considering these information, the intensities are obtained as:



\begin{equation}\label{IntensityPropAgParallel}
\begin{aligned}
S_{A_{g}}^{\parallel } \propto &\left\vert b\right\vert^{2}\left[\left( \cos^{2}\varphi +\left\vert \frac{c}{b}\right\vert \cos \theta _{cb}\sin ^{2}\varphi \right)^{2} \right]  \\
                       & + \left[\left\vert c\right\vert^{2} \sin \theta _{cb}^{2}\sin ^{4}\varphi \right],
\end{aligned}
\end{equation}%

\begin{equation}\label{IntensityPropB3gParallel}
S_{B_{3g}}^{\parallel } \propto \left\vert g\right\vert ^{2}\sin ^{2}\left( 2\varphi
\right) ,
\end{equation}%

\begin{equation}\label{IntensityPropAgPerp}
S_{A_{g}}^{\perp } \propto \left\vert b\right\vert^{2}\frac{( 1 -2\left\vert\frac{
c}{b}\right\vert \cos \theta _{cb} +\left\vert\frac{
c}{b}\right\vert^{2})}{4} \sin ^{2} \left( 2\varphi
\right),
\end{equation}%

\begin{equation}\label{IntensityPropB3gPerp}
S_{B_{3g}}^{\perp } \propto \left\vert g\right\vert ^{2}\cos ^{2}\left( 2\varphi
\right) .
\end{equation}
being $\theta_{cb}$ the phase difference $\theta_{c}$ - $\theta_{b}$. When $S_{mode} = 0$, then the vibrational mode reaches its minimum intensity. Thus, theoretical results show that the intensity dependence of active totally-symmetric phonon modes are intrinsically related with the polar angle $\varphi$ obtained experimentally. In the case of isotropic and higher symmetry materials, the totally-symmetric mode phase disappears when the square modulus in equation \ref{IntensityGeral} is taken, while for anisotropic materials with orthorhombic, monoclinic or triclinic symmetries, these factors persists, generating anomalous trends in the angular dependence\cite{ribeiro2015unusual}.

%
The experimental results show that the parallel-configuration polar response of the two observed $A_{g}^{1}$ and $A_{g}^{2}$ modes are both aligned, with the maximum intensity being reached when the incident light polarization is parallel to the major axis direction. The $|c/b|$ and $\theta_{cb}$ values extracted from the dark blue adjust line of the experimental data in pink spheres of Figure \ref{54} (c) are summarized in Table \ref{tab54}. The plot of Equation \ref{IntensityPropAgParallel} as a function of different values of the $\left\vert\frac{c}{b}\right\vert$ ratio and $\theta_{cb}$ makes it is possible to analyse the expected polar Raman intensity behaviour in diverse situations, as displayed in Figure S$4$ of the Supplementary Material. 

The dotted green line in Figure \ref{54} (c) indicates the conventional Raman scattering situation in which $\theta_{cb}=0$ (for example, when absorption is not taken into account through the inclusion of imaginary components in the Raman tensors). This case fits well the $B_{3g}^{1}$ and $B_{3g}^{2}$ data. The new approach using the imaginary components of the Raman tensors, the parallel-configuration polar response of the $A_{g}^{1}$ and $A_{g}^{2}$ modes are well described by Equation \ref{IntensityPropAgParallel}, both aligned, with the maximum intensity being reached when the incident light polarization is parallel to the sample's major axis direction. This analysis could indicate that the sample's major axis is along the armchair direction, in which these modes presents atomic displacement components, as shown in the DFT results of Figure \ref{51}. The High-Resolution Transmission Electron Microscopy (HRTEM) of the Supporting Information of Ref.\cite{wang2017short} states that the major axis of exfoliated GeSe samples is mainly along the armchair direction. From another side, the polar dependence of the $A_{g}^{3}$ and $A_{g}^{4}$ modes are slightly aligned in the perpendicular direction. This anisotropic optical response of active and backscattering-accessible Raman modes at different frequency ranges can them be used to identify the crystallographic orientation in particular GeSe samples, while manipulating with the need of precise angle alignment and after HRTEM measurements, although care must be taken due differences in absorption when different laser lines are used.

\begin{table}[h!]
  \centering
    \caption{\label{tab54} Vibrational modes irreducible representations, Raman tensor elements ratio and phase difference for the $A^{1}_{g}$, $A^{2}_{g}$, $A^{3}_{g}$, $A^{4}_{g}$ ($188.0$, $173.6$, $82.4$, and $41.0$ cm$^{-1}$, respectively), and $B^{1}_{3g}$ and $B^{2}_{3g}$ ($150.7$ and $39.0$ cm$^{-1}$, respectively) Raman-active modes analyzed.}
  \begin{ruledtabular}
    \begin{tabular}{ccc}
      Vibrational modes & Raman tensor elements    &  $\theta_{cb} (^\circ)$  \\
       \hline
        $A_{g}^{1}$ & $|c_{1}/b_{1}|=0.82$  & $85$  \\
        $A_{g}^{2}$ & $|c_{2}/b_{2}|=0.88$  & $100$  \\
        $A_{g}^{3}$ & $|c_{3}/b_{3}|=1.50$  & $89$  \\
        $A_{g}^{4}$ & $|c_{4}/b_{4}|=1.10$  & $150$  \\
        $B_{3g}^{1}$ & $|g|=75$  & - \\
        $B_{3g}^{2}$ & $|g|=45$  & - \\
    \end{tabular}
  \end{ruledtabular}
\end{table}

As observed in the fittings and in Figure S$4$ of the Supplementary Material, if the imaginary parts of the Raman tensor components are not taken into account, the theoretical curves in the previously derived equations do not reproduce the behaviour of the lobes observed in the parallel configuration for all the $A_{g}$ modes, the experimental response of the highly-absorptive character of this anisotropic material. To the best of our knowledge, this is the first polarization-resolved Raman study of GeSe encompassing the complete set of backscattering-accessible Raman-active modes for the low-frequency interlayer region including the imaginary parts of the Raman tensor components. In this material, the electron-phonon and electron-photon interactions must be taken into account, which is expressed in the imaginary components of the Raman tensors, similarly to the observed in black phosphorus\cite{ribeiro2015unusual,kim2015anomalous,ling2016anisotropic}. From the theoretical result in Table \ref{tab54}, no relative phase is expected for the $B_{3g}$ mode, in agreement with the experimental results. The disagreement between theory and experiment for the $A_{g}$ modes smaller lobes in cross-polarization was described in literature for other layered materials from the same family,\cite{xu2017plane,tan2017anisotropic} and can also be observed in black phosphorus\cite{ribeiro2015unusual} especially when the $633$ nm excitation laser line was used, but until now the reason of its observation is not well explained and is beyond the scope of this work. Also, a general behaviour plot similar to the Figure S$4$ of the Supplementary Material for the cross-polarization $A_{g}$ modes shows that the different $\theta_{cb}$ and $|c/b|$ values only change the absolute scale of the four-lobe polar dependence and does not add to this discussion.

The substrate used in the Raman experiments can develop fundamental role due to the classical interference of the multiple reflections observed when both substrate and sample thickness are of the same order of magnitude of the wavelength of light. This effect was broadly explored to enhance visibility and Raman signal for honeycomb-like graphene \cite{yoon2009interference,gao2009surface}, transition metal dichalcogenides MoS$_{2}$, WSe$_{2}$ and NbSe$_{2}$\cite{castellanos2010optical,benameur2011visibility,late2012rapid,zhang2015interference}, family IIIA metal monochalcogenides GaSe and GaS\cite{late2012rapid}, and orthorhombic black phosphorus \cite{kim2015anomalous,ling2016anisotropic}. As previously observed in black phosphorus\cite{kim2015anomalous,ling2016anisotropic} and expected for other in-plane anisotropic materials, the complex refractive index assumes different values according to the armchair and zigzag directions, which results in armchair/zigzag ratio of interference enhancement factors varying widely according to sample thickness and excitation laser line. This effect must be excluded by using, for example, the measurement geometry and substrate proposed here, otherwise the experimentally obtained $|c/b|$ ratio and the $\theta_{cb}$ values are compromised. It is also possible to exclude substrate-related enhancement factors posteriorly to the measurements by calculations, but it generates an additional step in these analysis. For black phosphorus, for example, the $A_{g}^1$ and $A_{g}^2$ modes of black phosphorus after the exclusion of the substrate effect for a $90$ nm thick sample for the $632.8$ nm laser line resulted in plots displaying similar behaviour comparing to the exposed here for GeSe\cite{kim2015anomalous}.

\section{Summary}

By combining density-functional perturbation theory, semiclassical Raman tensor analysis, and experimental polarization-resolved Raman spectroscopy, we establish a comprehensive description of the anisotropic vibrational response induced by the puckered low-symmetry orthorhombic GeSe structure over both high- and low-frequency spectral regions. All six backscattering geometry-allowed Raman-active modes with $A_{g}$ and $B_{3g}$ symmetries were identified and analyzed,including the shear modes. 

The polar intensity plot patterns observed experimentally for the totally symmetric $A_{g}$ modes, including the low-frequency regime, are unusual, presenting lobes not expected when the conventional semiclassical modelling is performed with Raman tensors with real components. The GeSe absorptive character in which the electron-phonon and electron-photon interactions play a role can be probed at the low-frequency level and, when the $633$ nm excitation laser line is used, it is necessary to include the imaginary components of the Raman tensors to take into account this fact and then to reproduce the experimental data behaviour. 

The anisotropy in the intensity polar dependence of the Raman-active optical modes to the low-frequency level were observed here and, beyond mode assignment, the results establish Raman spectroscopy as a sensitive probe of crystallographic orientation, interlayer coupling, and anisotropic lattice dynamics in GeSe. The complete Raman fingerprints reported here provide a practical reference for future investigations involving strain, defects, thickness-dependent phenomena, and other structural perturbations in orthorhombic monochalcogenides.



{\bf Acknowledgments}

The authors thank the Foundation for Research Support of Minas Gerais (FAPEMIG Grants No. APQ-$01922-21$, APQ-$01553-22$, APQ-$01638-23$, APQ-$03741-23$, APQ-$04229-23$, RED-$00081-23$, RED-$00079-23$, $RED-00223-23$), the National Council for Scientific and Technological Development (CNPq Grants No. $315650/2023-0$, $409300/2023-3$, $408319/2021-6$), the Agency for Financing Studies and Projects - FINEP, the Coordenação de Aperfeiçoamento de Pessoal de Nível Superior – Brazil (CAPES), and the INCT Nanocarbono for the financial and equipment support to this work. R.L. acknowledges the computational time at LCC-UFLA, CENAPAD-SP, CENAPAD-RJ/LNCC, and SDumont.  

{\bf ORCID iDs}


J. Ribeiro-Soares \href{https://orcid.org/0000-0001-9248-2243}{https://orcid.org/0000-0001-9248-2243}

L. M. Malard \href{https://orcid.org/0000-0003-4207-9653}{https://orcid.org/0000-0003-4207-9653}

B. R. A. Neves \href{https://orcid.org/0000-0003-0464-4754}{https://orcid.org/0000-0003-0464-4754}

Dattatray J. Late \href{https://orcid.org/0000-0003-3007-7220}{https://orcid.org/0000-0003-3007-7220}

A. Jorio \href{https://orcid.org/0000-0002-5978-2735}{https://orcid.org/0000-0002-5978-2735}

R. Longuinhos \href{https://orcid.org/0000-0003-1615-4672}{https://orcid.org/0000-0003-1615-4672}

\bibliography{bib_jenaina}
\addcontentsline{toc}{section}{ReferÃªncias}

\end{document}